%% file: main.tex
\documentclass[transmag,12pt]{IEEEtran}
\usepackage[shortlabels]{enumitem}
\usepackage[font=normalsize]{caption}
\usepackage{graphicx} % for pdf, bitmapped graphics files
\usepackage{epsfig} % for postscript graphics files
\usepackage{amsmath,amsthm,amssymb}  % amsmath packages
\usepackage{float}
\usepackage{cases,setspace,adjustbox}
\usepackage{cite}
\usepackage{array}
\usepackage[update,prepend]{epstopdf}
\usepackage{eqparbox}
\usepackage{url}
\usepackage{caption, subcaption}
\usepackage{xcolor}
\usepackage{mathtools}
\usepackage{bbm}
\usepackage{multirow}
\usepackage{multicol}

\usepackage{booktabs}
\usepackage[acronym]{glossaries}
\usepackage{comment}
\input{glossary}
\usepackage{siunitx}
\usepackage{soul}
\usepackage{tikz}
\usetikzlibrary{positioning,shapes.geometric,arrows.meta}
\usepackage{xcolor} 
\begin{document}
\title{When Does Better Beam Management Pay Off? Bottlenecks and Sizing for URLLC in 6G mmWave Cells}
\author{Sneihil Gopal, \IEEEmembership{Senior Member, IEEE} and Webert Montlouis,  \IEEEmembership{Fellow, IEEE}\\
Emails: \{sneihil.gopal, webert\_montlouis\}@ieee.org}
\maketitle
\input{abstract}
\input{Introduction}
\input{Beam_Management}
\input{Bottlenecks}
\input{Observation_to_Rule}
\input{Challenges}
\input{Conclusion}
\input{Author_Bio}
\begin{spacing}{0.88}
    \bibliographystyle{IEEEtran}
    \bibliography{references}
\end{spacing}
\end{document}

%% file: glossary.tex
\newacronym{3gpp}{3GPP}{3rd Generation Partnership Project}
\newacronym{5g}{5G}{fifth-generation}
\newacronym{6g}{6G}{sixth-generation}
\newacronym{nr}{NR}{New Radio}
\newacronym{gnb}{gNB}{next generation Node B}
\newacronym{ue}{UE}{user equipment}
\newacronym{mmwave}{mmWave}{millimeter wave}
\newacronym{fr3}{FR3}{Frequency Range 3}

\newacronym{rf}{RF}{radio frequency}
\newacronym{hbf}{HBF}{hybrid beamforming}
\newacronym{mimo}{MIMO}{multiple-input multiple-output}
\newacronym{hpbw}{HPBW}{half-power beamwidth}
\newacronym{ssb}{SSB}{synchronization signal block}
\newacronym{csirs}{CSI-RS}{channel state information reference signal}
\newacronym{rsrp}{RSRP}{reference signal received power}

\newacronym{urllc}{URLLC}{ultra-reliable low-latency communication}
\newacronym{embb}{eMBB}{enhanced mobile broadband}
\newacronym{mmtc}{mMTC}{massive machine-type communication}

\newacronym{edf}{EDF}{earliest deadline first}
\newacronym{pf}{PF}{proportional fair}
\newacronym{rr}{RR}{round robin}
\newacronym{ofdm}{OFDM}{orthogonal frequency-division multiplexing}
\newacronym{fdm}{FDM}{frequency-division multiplexing}
\newacronym{csi}{CSI}{channel state information}
\newacronym{cqi}{CQI}{channel quality indicator}
\newacronym{mcs}{MCS}{modulation and coding scheme}
\newacronym{bler}{BLER}{block error rate}
\newacronym{olla}{OLLA}{outer-loop link adaptation}

\newacronym{sinr}{SINR}{signal-to-interference-plus-noise ratio}
\newacronym{inr}{INR}{interference-to-noise ratio}
\newacronym{los}{LOS}{line of sight}
\newacronym{nlos}{NLOS}{non-line of sight}
\newacronym{isd}{ISD}{inter-site distance}
\newacronym{ci}{CI}{confidence interval}
\newacronym{isac}{ISAC}{Integrated Sensing and Communication}
\newglossaryentry{spatialdemand}{%
  name={spatial demand},
  description={The mean number of distinct beams that the waiting users need in a slot, with users inside the same beam counted once, taken from their beam reports before the RF-chain limit is applied}}

\newglossaryentry{masking}{%
  name={masking},
  description={The loss of a beam-management gain because users wait for an RF chain, so a better beam cannot reach them before their deadline}}

\newglossaryentry{rfthreshold}{%
  name={RF-chain threshold},
  plural={RF-chain thresholds},
  description={The fewest RF chains at which faster beam tracking delivers at least 80 percent of the benefit it delivers with ample RF chains}}

\newglossaryentry{thresholdlaw}{%
  name={threshold law},
  description={The observation that beam-management gains appear once the number of RF chains reaches the mean spatial demand, unless the transmit power budget binds first}}

\newglossaryentry{sizingprocedure}{%
  name={sizing procedure},
  plural={sizing procedures},
  description={An operator test that compares the spatial demand measured from beam reports with the deployed RF chains to decide whether to add RF chains or to invest in beam management}}

\newglossaryentry{succession}{%
  name={bottleneck succession},
  description={The order in which the scheduler, the RF chains and the transmit power budget limit URLLC reliability as load grows}}

%% file: abstract.tex
\begin{abstract}
Beam management keeps narrow millimeter wave (mmWave) beams in sixth-generation (6G) networks aligned with moving users and is considered key to ultra-reliable low-latency communication (URLLC), whose packets can face deadlines as short as a millisecond. Improvements such as faster tracking, which reduces misalignment and restores links sooner after blockage, are usually judged by single-user metrics, but practical base stations serve many users through hybrid beamforming with only a few radio frequency (RF) chains to limit cost and power. A better beam helps a user only if an RF chain is free to form it, the shared power budget can support it and the scheduler selects that user among competing traffic. This article asks when better beam management reduces missed URLLC deadlines in cells that also carry broadband and machine-type traffic. Evaluating these resources together in slot-level cell simulations, we find that the main bottleneck shifts from the scheduler to the RF chains and then to transmit power as load increases. The RF-chain bottleneck depends on the spatial demand, defined as the mean number of distinct beams that waiting users need per slot. Across $\mathbf{10}$ scenarios at $\mathbf{28}$ and $\mathbf{39}$\,GHz, the spatial demand predicts the number of RF chains needed to recover most of the faster-tracking gain in $\mathbf{38}$ of $\mathbf{40}$ configurations below the highest load, where power becomes the bottleneck instead. Because spatial demand can be counted from existing beam reports and queue information, operators can check whether a cell has too few RF chains before investing in beam management. This check is correct in $\mathbf{94}\,\%$ of simulated cases.
\end{abstract}

%% file: Introduction.tex
\section{Introduction}
\Gls{mmwave} bands for \gls{6g} offer wide channels but suffer severe path loss and blockage~\cite{rappaport2019above100}. Base stations mitigate this with narrow beams, relying on beam management (sweeping, tracking and recovery) to serve moving users~\cite{giordani2019tutorial}. Because a lost beam stalls a link for tens of milliseconds, robust beam management is critical for \gls{urllc}, which targets deadlines as short as $1$~ms~\cite{popovski2018urllc}. These tight deadlines occur in dense, mobile environments: factories with motion controllers and automated guided vehicles, intersections with fast-moving traffic and stadiums crowded with extended reality headsets. There, beams must track many users at once as \gls{urllc} shares the cell with broadband and machine-type traffic.

Beam management studies typically evaluate tracking or recovery on a single user, yet base stations serve many users with shared resources. To limit cost and power, they employ \gls{hbf} with a few \gls{rf} chains that each form one beam per slot~\cite{heath2016overview,sohrabi2016hybrid}. Active beams share the transmit power, and a scheduler decides which users to serve. Consequently, a better beam, one that is more accurately aligned or restored sooner after blockage, benefits a user only if an \gls{rf} chain is available, power is sufficient and the scheduler selects that user in time. Prior work has shown that \gls{hbf} gains depend on the scheduler~\cite{gomezcuba2022hybrid}, has optimized resource allocation when \gls{rf} chains are fewer than users~\cite{quan2025online} and has identified system-level bottlenecks that impede \gls{urllc}~\cite{maghsoudnia2024urllc}. Yet it remains unclear how these interacting constraints mask beam-management gains and whether the point where they stop doing so can be predicted.

Operators must therefore balance competing resource investments. Faster tracking consumes sweep airtime, adding \gls{rf} chains increases hardware and power costs and transmit power is bound by regulation and thermals. The wrong investment yields no gain. The core question is: \emph{will better beam management reduce missed \gls{urllc} deadlines in a given cell, or will another resource limit performance first?} This calls for a joint evaluation.

We address this using slot-level cell simulations, varying the tracking period, \gls{rf} chains, scheduler and power budget, individually and jointly, under identical user, traffic and blockage conditions. Evaluating $10$ deployment scenarios across $3$ traffic loads and $2$ carriers ($28$ and $39$\,GHz), we make three contributions. First, we identify a \gls{succession}: as load increases, the primary \gls{urllc} constraint shifts from the scheduler to the \gls{rf} chains and finally to transmit power. Second, we establish an empirical \gls{thresholdlaw} for the \gls{rf}-chain bottleneck based on the \gls{spatialdemand}, the mean number of distinct beams required by waiting users per slot. This demand predicts, to the nearest tested count, the number of \gls{rf} chains needed to recover most of the faster-tracking gain in $38$ of $40$ configurations below the highest load, including under blockage and interference. Third, because the \gls{spatialdemand} can be counted from existing beam reports and queue information, we translate this law into a \gls{sizingprocedure} whose \gls{rf}-chain decision agrees with simulation in $94\,\%$ of $318$ tested cases.

This threshold is driven by queueing dynamics. When required beams exceed available \gls{rf} chains, users wait for later slots, causing \gls{urllc} packets to miss deadlines regardless of beam quality. Once the chains satisfy this demand, beam quality governs reliability, until at the highest load transmit power is divided too thinly and becomes the new bottleneck. For operators, this yields a simple guiding principle: \emph{count the required beams, and invest in beam management only when \gls{rf} chains meet demand and power is not binding.}

The remainder of the paper is organized as follows. Section~\ref{sec:gates} traces a \gls{urllc} packet through the base station and outlines the evaluation setup. Section~\ref{sec:succession} presents the \gls{succession} and Section~\ref{sec:rule} the \gls{thresholdlaw} and the \gls{sizingprocedure}. Section~\ref{sec:challenges} discusses open challenges and Section~\ref{sec:conclusion} concludes.

%% file: Beam_Management.tex
\section{Why a Better Beam May Not Help}
\label{sec:gates}
This section traces a \gls{urllc} packet through an \gls{hbf} base station to show where a better beam can fail to help, then outlines our evaluation.

\textbf{Where a Packet Can Be Stopped.} In our model, each downlink \gls{urllc} packet has a $1\,$ms deadline, spanning $4$ slots of $0.25\,$ms, and must clear three gates before expiring. At each gate, a different bottleneck can stop it.

\textit{First gate: the scheduler.} Every slot, the scheduler ranks the waiting packets using one of three policies. \Gls{edf}, our baseline, serves the packet closest to expiry~\cite{liu1973edf}. \Gls{pf} favors users with strong channels relative to their past throughput, and \gls{rr} serves users in turn. Only \gls{edf} considers deadlines.

\textit{Second gate: a beam.} A packet also needs a beam. In our \gls{hbf} model, each \gls{rf} chain forms one beam per slot, and users inside the same beam's \gls{hpbw} can share it via \gls{fdm}. The base station therefore needs one beam per occupied direction rather than one per user. When waiting users demand more beams than there are \gls{rf} chains, the remaining users wait for a later slot. Because the fixed transmit-power budget is split evenly across active beams, doubling the number of beams cuts the power per beam by $3$~dB.

\textit{Third gate: beam quality.} Once assigned a beam, a packet is sent with the \gls{mcs} allowed by the reported \gls{cqi}, while \gls{olla} targets a \gls{bler} near $10\,\%$. This is where beam management acts. Every $20\,$ms, the base station sweeps a codebook of beams hierarchically at a cost of about $1\,\%$ of air time, and users report the strongest beam~\cite{giordani2019tutorial}. Between sweeps, moving users drift off their beams. A blockage, modeled with a $25\,$dB loss and a mean duration of about $150\,$ms~\cite{raghavan2019blockage}, is only detected at the next sweep, when the base station can switch to a weaker reflected path. A blocked user therefore waits about $10\,$ms on average for detection, or $40$ slots, leaving tight \gls{urllc} deadlines especially vulnerable. Faster tracking, the better beam we evaluate throughout, sweeps every $10\,$ms, halving the average detection delay and reducing beam drift but doubling the sweep overhead.

Improving beam management widens only the third gate. If a packet stops at the first or second gate, a better beam never reaches it.

\begin{figure}[t]
\centering
\includegraphics[width=0.95\columnwidth]{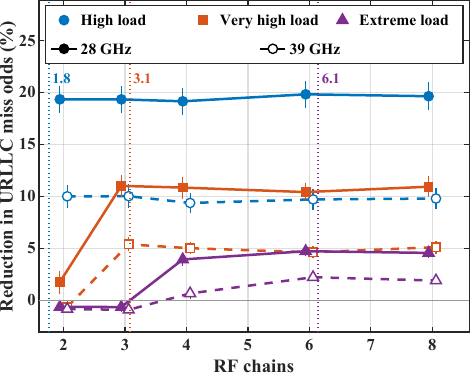}
\caption{Gain from faster beam tracking ($10$ instead of $20\,$ms sweeps) against the number of \gls{rf} chains. Dotted lines mark the \gls{spatialdemand}.}
\label{fig:masking}
\vspace{-1.25em}
\end{figure}

\textbf{Evaluation Setup.} We simulate a single-cell downlink at the slot level. The reference scenario resembles a busy urban road or factory floor, with $100$ users moving at up to $40\,$m/s in a cell of $115\,$m radius, served at $28\,$GHz over $200\,$MHz by a $64$-element array with a $32$-beam codebook and $33\,$dBm of transmit power. Path loss, \gls{los} probability and shadowing follow the urban microcell model of \cite{3gpp38901}, neighboring cells add a $6\,$dB interference margin in the reference setup and blockage follows a two-state Markov process. Of the users, $25\,\%$ carry \gls{urllc} traffic ($256$-bit packets every $20\,$ms), $40\,\%$ carry \gls{embb} ($\num{12000}$ bits every $50\,$ms, $4\,$ms deadline) and $35\,\%$ carry \gls{mmtc} ($512$ bits every $100\,$ms, $10\,$ms deadline). We scale packet arrival rates by $2$, $4$ and $8$ to create high, very high and extreme load regimes. Nine additional scenarios test generality. Together, the $10$ scenarios span arrays of $64$ to $\num{4096}$ elements with codebooks of $32$ to $\num{4096}$ beams, $100$ to $\num{1000}$ users and $200$ to $400\,$MHz of bandwidth, with the baseline number of \gls{rf} chains scaled from $8$ to $64$. Each scenario also runs at $39\,$GHz.

We compare individual and combined interventions, including changes to the tracking period, number of \gls{rf} chains, scheduler and power budget. Compared runs share paired random realizations of user positions, traffic and blockage. We report each effect as the percentage reduction in the odds of a \gls{urllc} deadline miss, which stays comparable whether misses are rare or common, averaged over $100$ seeds ($30$ for robustness checks) with a $95\,\%$ \gls{ci}. When misses are rare, it approximates the relative drop in the miss rate, and negative values mean higher miss odds. Packet-level simulators such as ns-3~\cite{mezzavilla2018endtoend} capture more of the protocol stack, whereas our slot-level model makes $\num{44160}$ paired simulation runs computationally tractable.

Fig.~\ref{fig:masking} shows the effect of faster beam tracking. At high load, the \gls{spatialdemand} is $1.8$, every tested chain count covers it and faster tracking cuts the \gls{urllc} miss odds by about $19\,\%$. At very high load, that gain almost vanishes with $2$ \gls{rf} chains ($2\,\%$) and returns to $11\,\%$ from $3$ chains onward, near the mean demand of $3.1$. At extreme load, faster tracking slightly hurts with $2$ or $3$ chains and stays below $5\,\%$ with more. At $39\,$GHz, the pattern is the same, with gains roughly half as large. The value of better beam management is therefore not a property of the technique alone but of the surrounding cell.

\textbf{Scope.} To isolate individual resources and their interactions at this scale, the model abstracts the physical layer through \gls{cqi}-to-\gls{mcs} mapping, splits power equally across active beams and lets neighbor cells schedule independently. It reports simulation rather than measurement, and measures thresholds on a grid of \gls{rf}-chain counts that doubles at each step. Section~\ref{sec:challenges} returns to the main limitations.

%% file: Bottlenecks.tex
\section{Bottlenecks in Succession}
\label{sec:succession}
\begin{figure}[t]
\centering
\includegraphics[width=0.95\columnwidth]{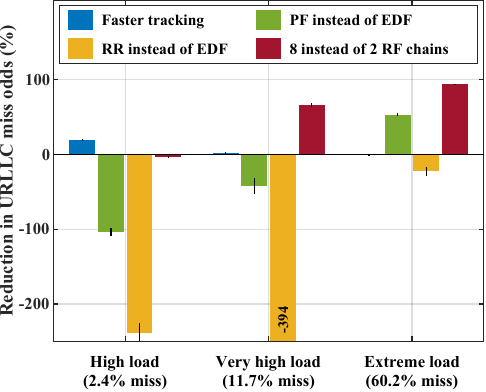}
\caption{Effect of four levers relative to \gls{edf} with $2$ \gls{rf} chains. Negative bars mean higher miss odds.}
\label{fig:levers}
\vspace{-1.25em}
\end{figure}

\begin{figure}[t]
\centering
\includegraphics[width=0.95\columnwidth]{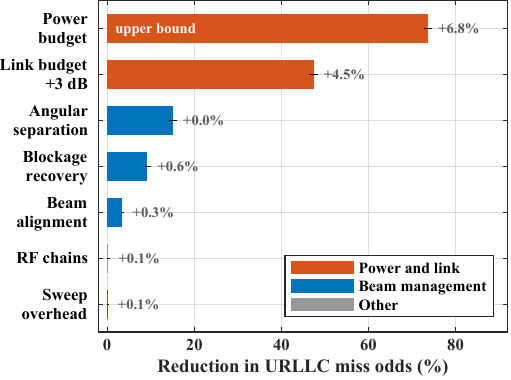}
\caption{Gain from relaxing one constraint at a time at extreme load with $8$ \gls{rf} chains.}% Labels give the goodput gain.}
\label{fig:power}
\vspace{-1.5em}
\end{figure}

As load grows in the reference scenario, the gate that limits \gls{urllc} reliability shifts from the scheduler to the \gls{rf} chains and then to the power budget. We call this order the \gls{succession}. Fig.~\ref{fig:levers} compares the levers that act on each gate, and Fig.~\ref{fig:power} isolates the last one.

\textbf{The Scheduler.} At high load the waiting users need $1.8$ beams per slot on average, so even $2$ \gls{rf} chains cover the mean demand. Adding chains then changes almost nothing, and about $2.4\,\%$ of \gls{urllc} packets miss their deadline with either $2$ or $8$ chains. The scheduler matters far more than the beam. With $2$ chains, replacing \gls{edf} by \gls{pf} raises the odds of a miss by $103\,\%$ and \gls{rr} by $239\,\%$, while faster tracking cuts them by only $19\,\%$ (Fig.~\ref{fig:levers}). Faster tracking still helps under \gls{pf} and \gls{rr}, but less, because a better beam is worth little to a packet the scheduler does not rank by its deadline. The cost of the wrong scheduler persists with ample chains. With $8$ chains at high and very high load, \gls{pf} and \gls{rr} still raise the odds of a miss by $27$ to $42\,\%$, more than faster tracking removes. %Under these conditions, 
The first investment is therefore a deadline-aware scheduler, which needs no new hardware.

\textbf{The RF Chains.} At very high load the waiting users need $3.1$ beams per slot, and $2$ \gls{rf} chains no longer cover the mean demand. The miss rate falls from $11.7\,\%$ with $2$ chains to $4.0\,\%$ with $8$, and the extra chains cut the miss odds by $66\,\%$, about six times the best gain from faster tracking. This is \gls{masking}. A user whose beam is restored sooner still waits for a free chain, so faster tracking cuts the miss odds by only $2\,\%$ with $2$ chains and by about $11\,\%$ from $3$ chains on, near the mean demand of $3.1$ (Fig.~\ref{fig:masking}). A paired factorial comparison confirms the interaction. At very high load, raising the \gls{rf} chains from $2$ to $8$ lets faster tracking cut the odds of a miss by a further $9.5\,\%$ ($95\,\%$ \gls{ci} $8.6$ to $10.4\,\%$). At extreme load the shortage is severe. With $2$ chains, $60\,\%$ of \gls{urllc} packets miss, and $8$ chains cut this to $8.5\,\%$, an $86\,\%$ drop in the miss rate and a $94\,\%$ reduction in miss odds. In this overload \gls{edf} becomes less effective. It serves the packets closest to expiry, which may already have insufficient time for service, and \gls{pf} has $53\,\%$ lower miss odds than \gls{edf}. The best scheduler therefore depends on whether the chains cover the demand. In this regime, adding chains helps far more than faster tracking.

\textbf{The Power Budget.} With $8$ chains at extreme load, more chains no longer help ($0.3\,\%$ lower miss odds). To find what binds instead, we relaxed one constraint at a time (Fig.~\ref{fig:power}). Removing the shared power constraint cuts the miss odds by $74\,\%$ and adds about $6.8\,\%$ goodput, while $3\,$dB more link margin cuts them by $47\,\%$. The beam management constraints follow far behind. Perfect angular separation yields $15\,\%$, instant blockage recovery $10\,\%$, perfect alignment $4\,\%$ and a free sweep nothing measurable. The cause is the fixed $33\,$dBm budget. The cell keeps $4.5$ beams active on average, corresponding to about $6.5\,$dB less power per beam than a single-beam transmission under equal power sharing. Power also masks beam management. With full power on every beam, faster tracking cuts the miss odds by $21\,\%$ instead of $5\,\%$, and $3\,$dB more link margin alone doubles its gain to $10\,\%$. This is also why the tracking gain at extreme load appears at $4$ chains, below the mean demand of $6.1$ (Fig.~\ref{fig:masking}). Each further active beam splits the fixed power budget again, so power becomes limiting even before the spatial demand is fully covered. Once it does, improving link margin or power allocation may matter more than adding chains or improving beam management. The full-power-per-beam result is a diagnostic upper bound, not a feasible allocation.

\begin{figure}[t]
\centering
\includegraphics[width=0.95\columnwidth]{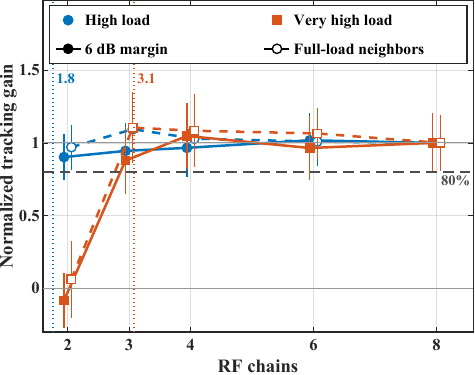}
\caption{Tracking gain normalized to its value with $8$ \gls{rf} chains, with a fixed $6\,$dB interference margin and with six fully loaded neighbor cells. The dashed line marks $80\,\%$ of the full gain.}
\label{fig:interference}
\vspace{-1.25em}
\end{figure}

\textbf{Robustness.} The observed transition is not limited to the reference interference assumptions. We replaced the $6\,$dB interference margin with six neighbor cells that serve their own users with their own beams. With neighbors at full load, the mean \gls{inr} on scheduled links is $7.0$, $8.5$ and $9.4\,$dB at the three loads, while \gls{olla} maintains a \gls{bler} near its $10\,\%$ target. Interference shrinks the tracking gain with $8$ chains from $20$ to $14\,\%$ at high load, from $10$ to $6\,\%$ at very high load and from $4$ to $2\,\%$ at extreme load, where the \gls{urllc} miss rate rises from $9.3\,\%$ to $16.2\,\%$. Yet when each curve is normalized by its gain with $8$ chains, the curves with and without neighbors step up at the same chain count (Fig.~\ref{fig:interference}), consistent with a transition set by the number of beams that waiting users need rather than link quality alone. At extreme load the gains are too small to normalize reliably, but in both cases they first appear at $4$ chains.

Where tracking provides a measurable benefit, the transition also remains unchanged for blockage losses of $15$ and $25\,$dB, mean blockage durations from $50$ to $500\,$ms and recovery either at the next sweep or as soon as the path clears. At $39\,$GHz the transition remains at a similar chain count, although the tracking gains are about half as large. Across all $10$ scenarios and both carriers, the transition occurs at $2$ to $16$ chains depending on the cell. Section~\ref{sec:rule} turns this relationship into a sizing procedure.

%% file: Observation_to_Rule.tex
\section{From Observation to Rule}
\label{sec:rule}
Section~\ref{sec:succession} showed that faster tracking delivers most of its gain only once the \gls{rf} chains cover the \gls{spatialdemand}. To act on this, an operator needs to know how many chains are enough, how to measure the demand in a live cell and what to do with the result. This section answers each question in turn and combines the answers into a sizing procedure.

\textbf{How Many Chains Are Enough.} For each of the $60$ configurations ($10$ scenarios, $3$ loads and $2$ carriers), we measured the \gls{rfthreshold}, the fewest \gls{rf} chains at which faster tracking delivers at least $80\,\%$ of its gain with ample chains. This gain is significant in all of them, with its $95\,\%$ \gls{ci} excluding zero. Chain counts were tested on a grid that doubles at each step ($2$, $4$, $8$ and so on up to $64$). We then predicted the threshold as the smallest tested count that reaches the \gls{spatialdemand}, measured with ample chains so that no user is held back.

\begin{figure}[t]
\centering
\includegraphics[width=0.95\columnwidth]{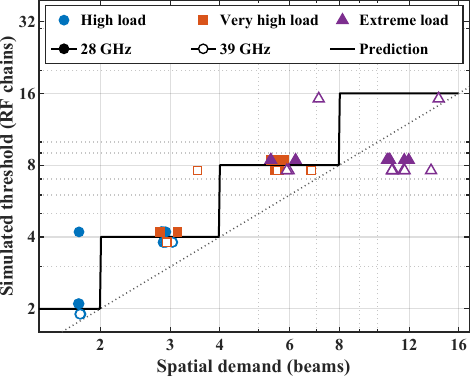}
\caption{Simulated \gls{rfthreshold} against \gls{spatialdemand}. The staircase is the prediction.}
\label{fig:law}
\vspace{-1.25em}
\end{figure}

Across these configurations the demand spans $1.8$ to $14.2$ beams and the threshold $2$ to $16$ chains (Fig.~\ref{fig:law}). The prediction matches the simulated threshold in $38$ of the $40$ configurations below extreme load, and the two mismatches are within one grid step. At extreme load it predicts one step too many in $13$ of $20$ configurations, because power limits the tracking gain before the chains cover the demand (Section~\ref{sec:succession}). All $60$ predictions lie within one step. We call this relationship the \gls{thresholdlaw}. In short, faster tracking delivers most of its gain once the chains reach the mean demand.

\textbf{Why the Mean, Not the Peak.} The law uses the mean demand because short bursts above the chain count do not necessarily cause misses. With a \gls{urllc} deadline of $4$ slots, a user left waiting can still be served in a later slot. Only when demand exceeds the chains persistently do waiting users accumulate and mask the beam-management gain. A rule based on peaks, requiring that the chains cover the demand in $80\,\%$ of slots, raises twice as many false alarms as the mean rule.

\textbf{Measuring Demand in a Live Cell.} The law needs the demand with ample chains, but a live cell can only measure it with the chains it has. Users already report their strongest beams after \gls{ssb} or \gls{csirs} measurements~\cite{giordani2019tutorial}. In each slot, the base station takes the users with queued packets and counts the distinct beams they need, counting users inside the \gls{hpbw} of the same beam once. Averaged over the busy slots of a period such as the busy hour, this count is the measured demand. It needs no extra over-the-air signaling, only a per-slot sort of the waiting users.

With enough chains, the measured demand equals the ample-chain value within $29\,\%$, with a median ratio of $1.0$. With too few, waiting users accumulate and the measured demand is inflated by a median factor of $3.8$ and up to $7$. This inflation helps. It pushes the measured demand further above the deployed chains exactly when they are short, so a shortage stands out even though the ample-chain demand cannot be measured directly.

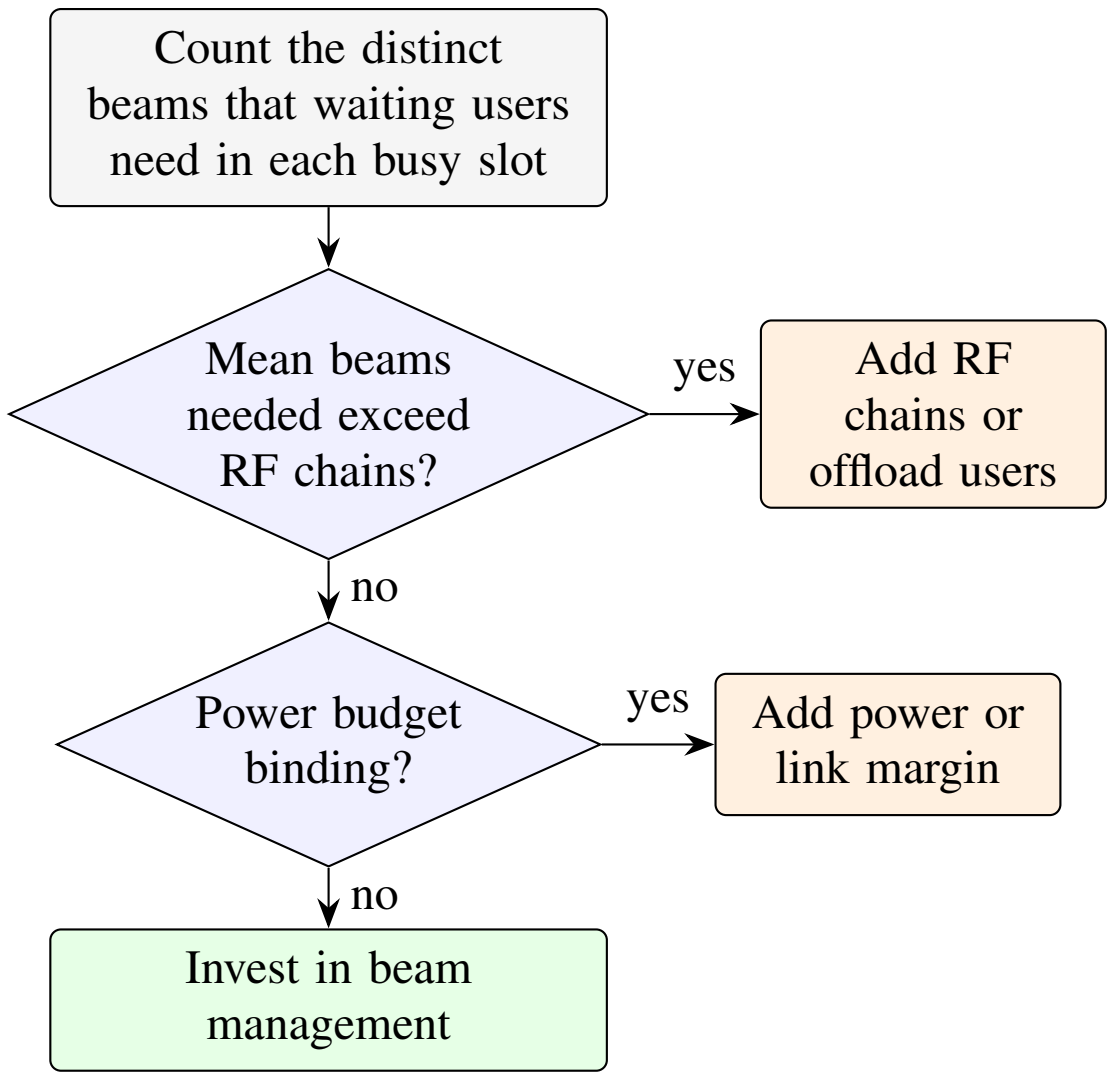
\begin{figure}[t]
\centering
\input{Figures/procedure}
\caption{\Gls{sizingprocedure}.}
\label{fig:procedure}
\vspace{-1.5em}
\end{figure}

\textbf{The Sizing Procedure.} These results combine into a three-step check, the \gls{sizingprocedure} (Fig.~\ref{fig:procedure}). First, if the measured demand exceeds the deployed chains, the cell needs more \gls{rf} chains or should offload users. Second, if the chains suffice, the operator checks whether the power budget binds, as in Section~\ref{sec:succession}. Only when neither binds is improved beam management the right investment.
We tested the first step, the \gls{rf}-chain decision, in $318$ cases covering every combination of scenario, load, carrier and deployed chain count. It is correct in $94\,\%$ of them, $98\,\%$ below extreme load and $83\,\%$ when the chains are within a factor of two of the demand, where the decision is hardest. It misses one real shortage. Of its $18$ false alarms, $13$ occur at extreme load, where power rather than the chains masks the gain. These are the cases the power check is meant to catch. A simple indicator, such as the share of scheduled links at the lowest \gls{mcs}, could serve, but we have not validated it.

Two cautions apply. First, the mean should be taken over the period the cell must serve, since a demand that peaks only at events is missed by a daily average. Second, the law was derived with equal power per beam, so it should be rechecked where power is allocated unevenly.

%% file: Figures/procedure.tex
\begin{tikzpicture}[
  node distance=4mm and 6mm, font=\footnotesize, >={Stealth[length=2mm]},
  box/.style={draw, rounded corners=2pt, align=center, text width=34mm,
    minimum height=8mm, fill=gray!8},
  test/.style={draw, diamond, aspect=2.2, align=center, inner sep=1pt,
    text width=19mm, minimum width=36mm, fill=blue!6},
  act/.style={draw, rounded corners=2pt, align=center, text width=20mm,
    minimum height=8mm, fill=orange!12}]
\node[box] (count) {Count the distinct beams that waiting users need in each busy slot};
\node[test, below=of count] (rf) {Mean beams needed exceed RF chains?};
\node[act] (addrf) at ([xshift=40mm]rf) {Add RF chains or offload users};
\node[test, below=of rf] (pw) {Power budget binding?};
\node[act] (addpw) at ([xshift=37mm]pw) {Add power or link margin};
\node[box, below=of pw, fill=green!10] (bm) {Invest in beam management};
\draw[->] (count) -- (rf);
\draw[->] (rf) -- node[above]{yes} (addrf);
\draw[->] (rf) -- node[right]{no} (pw);
\draw[->] (pw) -- node[above]{yes} (addpw);
\draw[->] (pw) -- node[right]{no} (bm);
\end{tikzpicture}

%% file: Challenges.tex
\section{Open Challenges}
\label{sec:challenges}
The threshold law and the \gls{sizingprocedure} tell an operator when beam management pays off in one cell with a fixed power budget. Five directions would extend them toward \gls{6g} networks.

\textbf{Power-Aware Sizing.} The law counts beams but not the power behind them, which helps explain why it over-predicts at extreme load and why most false alarms of the procedure occur there. The power check in the procedure therefore remains its weakest step. A rule that counts the required beams together with the power each one needs to reach a target \gls{mcs} could close this gap. Power allocation across beams, rather than an equal split, is a natural lever, since the cell could then trade beams for link margin when power binds.

\textbf{Sensing-Aided Beam Management.} \Gls{isac}~\cite{liu2022isac} could track users with fewer sweeps, reducing sweep overhead and blockage recovery delay. Our results temper this promise. Such gains act mainly on the third gate, so they can remain masked below the \gls{rf}-chain threshold and shrink under schedulers that ignore deadlines. Sensing may be more valuable for a different task. It could estimate user angles before new beam reports arrive, predict the \gls{spatialdemand} and warn of a shortage before packets start to miss.

\textbf{Digital Twins.} A digital twin of a cell~\cite{khan2022digitaltwin} could replace a generic rule with a cell-specific answer. Replaying estimates of the cell's user positions, traffic and blockages, it could run the same paired comparisons we used here, measure the threshold directly and test the power check that we could not validate. The open question is how faithfully a twin must reproduce mobility, traffic and blockage for its threshold to transfer to the real cell.

\textbf{Standards and Energy.} \gls{3gpp} Release~$18$ introduced network energy-saving enhancements involving antenna-port and transceiver-chain adaptation, while Release~$19$ supports machine-learning-based beam prediction. The sizing procedure connects these directions. At high load, chains beyond the \gls{spatialdemand} left the \gls{urllc} miss rate unchanged ($2.4\,\%$ with $2$ or $8$ chains), suggesting that excess chains could be deactivated without reducing reliability. Such decisions would also need to account for other traffic and future demand. A cell-level \gls{spatialdemand} report, built from existing beam reports and queue information, could feed the sizing procedure and guide both chain deactivation and beam prediction.

\textbf{Coordination and New Bands.} Our neighbor cells schedule independently. Coordinated scheduling across cells couples their queues and may move the threshold, which interference alone did not do in our experiments. The law also suggests how the threshold might scale with beamwidth. In \gls{fr3}~\cite{kang2024uppermid}, wider beams could each serve more users, reducing the required \gls{rf} chains. At sub-terahertz frequencies~\cite{rappaport2019above100}, narrower beams could spread users across more beams and raise the threshold. These effects depend on array design and user geometry and remain to be tested.

Across these directions, the common thread is that a new beam-management technique should be judged in the cell where it runs, against the scheduler, the \gls{rf} chains and the power budget it shares. Counting the \gls{spatialdemand} first is a simple way to tell whether a technique can pay off there.

%% file: Conclusion.tex
\section{Conclusion}
\label{sec:conclusion}
A better beam lowers \gls{urllc} misses only when the packet reaches it. As load grows in the evaluated scenarios, reliability is limited in turn by the scheduler, the \gls{rf} chains and the power budget. The \gls{rf}-chain boundary follows \gls{spatialdemand} rather than link quality alone: below it, the shortage of chains masks faster tracking, and above it the gain returns. This \gls{thresholdlaw} predicts the required chains to the nearest tested count in $38$ of $40$ configurations below extreme load. Because demand can be counted from existing beam reports and queue information, the law yields a \gls{sizingprocedure} whose \gls{rf}-chain decision matches simulation in $94\,\%$ of $318$ tested cases. Beam management, \gls{rf} chains and power should therefore be dimensioned together. Operators should count the beams that waiting users need, and invest in beam management when the \gls{rf} chains cover them and the power budget is not binding.

%% file: Author_Bio.tex
\section*{Biographies}
\label{sec:bio}
\small
\noindent\textbf{Sneihil Gopal} (Senior Member, IEEE) received the Ph.D. degree from the Indraprastha Institute of Information Technology Delhi (IIIT-Delhi), India. Her research focuses on optimization of wireless networks and on machine learning for wireless systems, with recent work on beam management, radio resource allocation and reliability in \gls{mmwave} and 6G networks.

\noindent\textbf{Webert Montlouis} (Fellow, IEEE) earned the Ph.D. degree from Northeastern University in Boston, MA. He founded WEMSS Laboratory LLC and serves as its CSO. His research interests include multi-channel system architecture, sensing, next-generation radar systems, wireless communications (6G and beyond), artificial intelligence, quantum information science, digital signal processing and biomedical signal processing.